\PassOptionsToPackage{colorlinks=true,linkcolor=blue,citecolor=blue,urlcolor=blue}{hyperref}
\IfFileExists{libertine.sty}{}{\PassOptionsToPackage{expansion=false}{microtype}}

\documentclass[sigconf]{acmart}

\usepackage{multirow}
\usepackage{algorithm}
\usepackage[noend]{algorithmic}
\usepackage{xcolor}
\usepackage{colortbl}
\usepackage{subcaption}
\usepackage{float}
\usepackage{stfloats}   
\usepackage{balance}
\usepackage{microtype}
\usepackage{textcomp}
\usepackage{enumitem}
\usepackage{pifont}     

\setlist{topsep=2pt, partopsep=0pt, itemsep=1pt, parsep=2pt, leftmargin=*}

\copyrightyear{2027}
\acmYear{2027}
\setcopyright{cc}
\setcctype{by}
\acmConference[ASPDAC '27]{32nd Asia and South Pacific Design Automation Conference}{January 25--28, 2027}{Tokyo, Japan}
\acmBooktitle{32nd Asia and South Pacific Design Automation Conference (ASPDAC '27), January 25--28, 2027, Tokyo, Japan}
\acmDOI{10.1145/3840404.3848347}
\acmISBN{979-8-4007-2923-2/2027/01}

\newcommand{\nrow}{\mathit{row}}
\newcommand{\ncol}{\mathit{col}}

\begin{document}

\title{SRAM Bitcell-Peripheral Co-Optimization Under Array-Level Yield Constraints}

\newcommand{\repourl}{https://github.com/ShenShan123/OpenYield.git}

\author{Yikai Wang}
\affiliation{
  \institution{Institute of Microelectronics of the Chinese Academy of Sciences}
  \city{Beijing}
  \country{China}
}

\email{wangyikai26@mails.ucas.ac.cn}

\author{Yiheng Wu}
\affiliation{
  \institution{Southeast University}
  \city{Nanjing}
  \country{China}
}
\email{wuyiheng@seu.edu.cn}

\author{Junhao Ma}
\affiliation{
  \institution{Institute of Microelectronics of the Chinese Academy of Sciences}
  \city{Beijing}
  \country{China}
}

\email{majunhao26@mails.ucas.ac.cn}

\author{Can Wang}
\affiliation{
  \institution{Nanjing University of Science and Technology}
  \city{Nanjing}
  \country{China}
}
\email{wangcan\_01@njust.edu.cn}

\author{Kaiqi Huang}
\affiliation{
  \institution{Shenzhen University}
  \city{Shenzhen}
  \country{China}
}
\email{kaiqihuang2005@gmail.com}

\author{Zhuohua Liu}
\affiliation{
  \institution{Beihang University}
  \city{Beijing}
  \country{China}
}
\email{zhuohualiu@buaa.edu.cn}

\author{Shan Shen$^*$}
\affiliation{
  \institution{Nanjing University of Science and Technology}
  \city{Nanjing}
  \country{China}
}
\email{shanshen@njust.edu.cn}

\author{Wei W. Xing$^*$}
\affiliation{
  \institution{University of Sheffield}
  \city{Sheffield}
  \country{United Kingdom}
}
\email{w.xing@sheffield.ac.uk}

\renewcommand{\shortauthors}{Y. Wang et al.}
\thanks{
This work was supported by the Fundamental Research Funds for the Central Universities (Grant No. 30925010605, 30924012004), Jiangsu Provincial Major Science and Technology Project (Grant No. BG2025012). This work was conducted when Yikai Wang, Yiheng Wu, and Junhao Ma were with Nanjing University of Science and Technology, Nanjing, China.
$^*$Corresponding authors: S. Shen, W. Xing.
}

\begin{abstract}
SRAM peripheral circuits are shared across many bitcells. They are traditionally sized through single-cell or worst-case corner analysis, never searched jointly with the bitcell under a realistic array-level yield constraint. Two separate obstacles stand in the way, both growing with the bitcell count: the circuit size, which slows every SPICE call, and the number of process-variation parameters, which reaches tens of thousands for a modest macro, far beyond what a surrogate model of yield can take as input. We introduce a physically derived equivalent-circuit reduction, validated against full-array simulation (delay error $\leq0.28\%$, average-power error $\leq1.27\%$), that keeps only the accessed read/write path---one row, one column, and the peripheral circuits---at transistor level. It reduces the circuit size from $O(\nrow\times\ncol)$ to $O(\nrow{+}\ncol)$, and, since process variation needs to be sampled only on that path, it reduces the process-variation dimensionality in the same way. This makes it possible, for the first time, to train a yield estimator offline and query it online, jointly searching bitcell, peripheral, and array architecture under a 90\% yield constraint. Across eight optimization algorithms, the best-performing solution cuts read delay by 47.8\% and area by 26.8\% while meeting the yield target, suggesting conventional peripheral designs carry recoverable margin. The framework is publicly available at \href{https://github.com/ShenShan123/OpenYield}{OpenYield:URL}.
\end{abstract}
\keywords{SRAM, yield-constrained optimization, peripheral circuits, reduced-order model, process variation, tabular foundation model}

\maketitle
\raggedbottom

\section{Introduction}
\label{sec:intro}

Static random-access memory (SRAM) accounts for roughly 70\% of the transistors in a modern SoC~\cite{start} and, built from minimum-size devices, is among the circuits most exposed to process variation at scaled nodes~\cite{introduction1}. Because an SRAM macro's array-level yield is the product of every per-cell yield, a per-cell failure probability of $10^{-6}$ already produces a $\sim$23\% failure rate at 32\,KB~\cite{ymca}. Yield is therefore not a property of a single cell but a population quantity, defined only once a full array of cells is considered with the circuits that read and write them.

Those circuits, the sense amplifier (SA), the wordline driver (WLD), and the precharge circuit (PRC), are shared across every cell on a column or a row rather than owned by any one of them, and their sizing has historically followed a different logic than the array-level yield they are meant to guarantee. Replica-bitline techniques time the SA enable against a worst-case corner, deriving margin from one pessimistic operating point rather than from the statistical distribution of the array~\cite{amrutur1998}. A corner is a single point; yield is a population; the two have rarely met in one design loop.

Existing SRAM optimization frameworks each cover part of this problem. OpenRAM~\cite{openram} generates memory architectures from fixed transistor sizes. MOIL~\cite{moil} performs multi-objective bitcell sizing with incremental learning. Our earlier OpenOpt~\cite{openopt} accelerates SRAM sizing with an equivalent-circuit model of the array. OpenACMv2~\cite{openacmv2} sizes the bitcell and the array architecture in two decoupled stages. OpenYield~\cite{openyield}, the closest work, instantiates realistic SA offset and WLD skew and models them jointly with the bitcell for yield analysis. All of them share one limitation: the peripheral circuits are fixed inputs, simulated at best but never searched, and none of them sizes bitcell, periphery, and array architecture together under an array-level yield constraint.

Two obstacles, both growing with array size but of different nature, explain this gap. The first is simulation cost, set by circuit size. A peripheral circuit sees the whole array: the SA and PRC load a bitline shared by all $\nrow$ cells of a column, and the WLD drives a wordline shared by all $\ncol$ cells of a row, so peripheral sizes cannot be evaluated on a single cell. SPICE, however, solves the nodal equations of the whole netlist at every time step, and the node count of a transistor-level $\nrow\times\ncol$ array grows with its bitcell count, as $O(\nrow\times\ncol)$, so every call slows as the array grows. An equivalent circuit that preserves the array's loading with far fewer nodes is therefore a prerequisite.

The second obstacle is the dimensionality of process variation: the number of random process parameters drawn per Monte Carlo instance, a quantity distinct from the node count above. OpenYield models 18 process-variation parameters per cell, verified on a $3\times2$ array (108 parameters) and a $32\times2$ array (1152 parameters)~\cite{openyield}. Without reduction, a $\nrow\times\ncol$ sub-array carries $18\,\nrow\times\ncol$ process-variation parameters, again $O(\nrow\times\ncol)$, reaching 73{,}728 at the $64\times64$ scale. At this dimensionality a surrogate model of yield can no longer be used. Importance-sampling and surrogate-based yield estimators~\cite{dolecek2008, xing2024, fusis2025, liu2023} are all defined on the full process-variation vector, whose dimensionality grows with array area, and a tabular foundation model (TFM) such as TabPFN~\cite{tabpfn2023, tabpfn} accepts a bounded number of input features (500 for the TabPFN v2 model used here~\cite{tabpfn}), so at tens of thousands of process parameters the raw input no longer fits the model.

This work removes both obstacles with one physical observation: during an access, an unselected cell's access transistors are off, so the cell acts on the accessed path only as a load. Building on it, we search bitcell, peripheral, and array-architecture variables jointly under a 90\% array-level yield constraint. Our contributions are:

\begin{itemize}
  \item A physics-based reduced-order model (ROM) of the SRAM read/write path that keeps only the accessed row, the accessed column, and the peripheral circuits at transistor level and replaces every idle cell with a port-wise equivalent, reducing the circuit size from $O(\nrow\times\ncol)$ to $O(\nrow{+}\ncol)$ within 0.28\% delay and 1.27\% average-power error of full-array SPICE. Because idle cells carry no first-order process variation either, the same model reduces the process-variation dimensionality from $O(\nrow\times\ncol)$ to $O(\nrow{+}\ncol)$, i.e., from sub-array area to perimeter.
  \item To our knowledge, the first joint search space in which the SA, WLD, and PRC sizes (17 design variables) are optimized together with the bitcell and the array architecture.
  \item Built on the ROM, a fast array-level yield evaluation, a TabPFN estimator trained offline and queried in about 5.4\,s per candidate, and a yield-constrained optimization strategy that applies one feasibility-first rule to eight structurally different optimizers. The best solution cuts read delay by 47.8\% and area by 26.8\% at 90\% yield, and an ablation against full Monte Carlo shows that the ROM and the collapse preserve every feasibility decision.
\end{itemize}

\section{Problem Formulation}
\label{sec:formulation}

\subsection{Three-Level Design Variables}

Table~\ref{tab:design_space} lists the design space, organized in three levels; array sizes are written as $\nrow\times\ncol$ throughout. The \emph{bitcell} level sets four continuous sizes and the NMOS/PMOS threshold flavors $\gamma_N,\gamma_P$. The \emph{architecture} level sets the row count $\nrow$, the column count $\ncol$, and the column-mux ratio $\mu$, subject to the capacity constraint $\nrow\times\ncol\times n_a = 262{,}144$ bits (32\,KB), where $n_a$ is the number of sub-arrays. The \emph{peripheral} level holds 17 design variables: 5 for the SA (2 widths, 1 length, 2 threshold flavors), 3 for the PRC (1 width, 1 length, 1 flavor), and 9 for the WLD (2 widths and 2 flavors for each of its NAND and INV stages, plus one shared channel length). With the 6 bitcell and 3 architecture variables, the space has $6+3+17=26$ dimensions, 14 continuous and 12 categorical. The 17 peripheral variables are design variables, not process-variation parameters; process variation is modeled separately (Section~\ref{sec:collapse}).

\begin{table}[t]
\centering
\caption{The 26-dimensional design space (6 bitcell, 3 architecture, and 17 peripheral design variables). In prior optimization frameworks only the bitcell rows are search variables; architecture, SA, PRC, and WLD variables are either fixed or searched in a decoupled stage.}
\label{tab:design_space}
\renewcommand{\arraystretch}{1.0}
\footnotesize
\setlength{\tabcolsep}{4pt}
\resizebox{\columnwidth}{!}{%
\begin{tabular}{l l l l}
\toprule
\textbf{Level} & \textbf{Symbol} & \textbf{Definition} & \textbf{Range} \\
\midrule
\multirow{4}{*}{Bitcell}
  & $W_\mathrm{PD},\,W_\mathrm{PU}$ & Pull-down/pull-up widths & {[45, 135]\,nm} \\
  & $W_\mathrm{PG}$               & Pass-gate width        & {[67.5, 202.5]\,nm} \\
  & $L_\mathrm{cell}$             & Channel length         & {[40, 80]\,nm}  \\
  & $\gamma_N,\;\gamma_P$         & NMOS/PMOS $V_t$ flavor & \{VTL, VTG, VTH\} \\
\midrule
\multirow{3}{*}{Arch}
  & $\nrow$                       & Row count              & \{8, 16, \ldots, 512\} \\
  & $\ncol$                       & Column count           & \{8, 16, \ldots, 256\} \\
  & $\mu$                         & Column-mux ratio       & \{1, 2, 4, 8\} \\
\midrule
\multirow{3}{*}{SA}
  & $W_\mathrm{SA,p},\,W_\mathrm{SA,n}$
                         & PMOS/NMOS widths       & {[45, 1000]\,nm} \\
  & $L_\mathrm{SA}$       & Channel length         & {[50, 150]\,nm}  \\
  & $\gamma_\mathrm{SA,p},\,\gamma_\mathrm{SA,n}$
                         & PMOS/NMOS $V_t$ flavor & \{VTL, VTG, VTH\} \\
\midrule
\multirow{3}{*}{PRC}
  & $W_\mathrm{PRC,p}$            & PMOS width             & {[90, 1000]\,nm} \\
  & $L_\mathrm{PRC}$              & Channel length         & {[50, 150]\,nm}  \\
  & $\gamma_\mathrm{PRC}$         & PMOS $V_t$ flavor      & \{VTL, VTG, VTH\} \\
\midrule
\multirow{3}{*}{WLD}
  & $W_\mathrm{NAND,p/n},\,W_\mathrm{INV,p/n}$ & NAND/INV P/N widths & {[45, 1000]\,nm} \\
  & $L_\mathrm{WLD}$              & Channel length (shared)& {[40, 200]\,nm}  \\
  & $\gamma_\mathrm{WLD}$         & NAND/INV P/N $V_t$ flavors & \{VTL, VTG, VTH\}$^{\times4}$ \\
\bottomrule
\end{tabular}
}
\end{table}

\subsection{Objective and Yield Constraint}

Single-objective optimizers (simulated annealing, particle swarm optimization (PSO), constrained Bayesian optimization (CBO), Circuit Prior Network (CPN)~\cite{cpn}, SMAC, RoSE-Opt) maximize the figure of merit (FoM)
\begin{equation}
  \text{FoM}(x) = \log_{10}\!\left(\frac{\text{SNM}_\text{min}}{P_\text{max}\cdot D_\text{max}\cdot\sqrt{\text{Area}}}\right),
  \label{eq:fom}
\end{equation}
where $\text{SNM}_\text{min}=\min(\text{SNM}_\text{hold},\text{SNM}_\text{read},\text{SNM}_\text{write})$ is the smallest of the hold, read, and write static noise margins (SNMs) of the bitcell, $D_\text{max}=\max(D_\text{rd},D_\text{wr})$, and $P_\text{max}=\max(P_\text{rd},P_\text{wr})$; multi-objective optimizers (NSGA-II, MOEA/D) instead minimize $\mathbf{F}(x)=[-\text{SNM}_\text{min}$, $P_\text{max}$, $D_\text{max}$, $\text{Area}]^\top$ directly. Read-path yield is defined at the array level,
\begin{equation}
  Y(x) = \Pr\!\left(\text{pass}(x,\xi) \wedge t_\text{read}(x,\xi) < t_\text{lim}\right) \geq Y_\text{tgt},
  \label{eq:yield}
\end{equation}
where $\xi\sim\mathcal{N}(\mu_\xi,\text{diag}(\sigma_\xi^2))$ is the vector of process-variation parameters (local mismatch), $Y_\text{tgt}=90\%$, $t_\text{read}$ is the read-path delay of a single sub-array, and $t_\text{lim}$ is the read-timing limit imposed on it (values in Section~\ref{sec:results}). The macro-level read delay reported in the results adds the selection-tree and column-mux overheads of Section~\ref{sec:rom} on top of $t_\text{read}$. The constraint is enforced uniformly across all eight optimizers (Section~\ref{sec:cpn}); only solutions satisfying Eq.~\eqref{eq:yield} enter the final result set.

Read delay is the yield metric because the read path is where the bitcell meets the shared periphery, but $\text{pass}(x,\xi)$ adds further checks: each Monte Carlo sample first has its hold, read, and write SNM measured on the accessed cell from butterfly curves~\cite{seevinck1987} and a write transient run, and only samples with three positive margins and a completed write proceed to the read transient; any other sample, including a non-converging one, counts as a failure. Margin size enters only through $\text{SNM}_\text{min}$ in Eq.~\eqref{eq:fom}; disturb, leakage, and coupling faults are not constrained (Section~\ref{sec:limitations}).

\section{Methodology}
\label{sec:method}

\begin{figure}[!t]
  \centering
  \includegraphics[width=\linewidth]{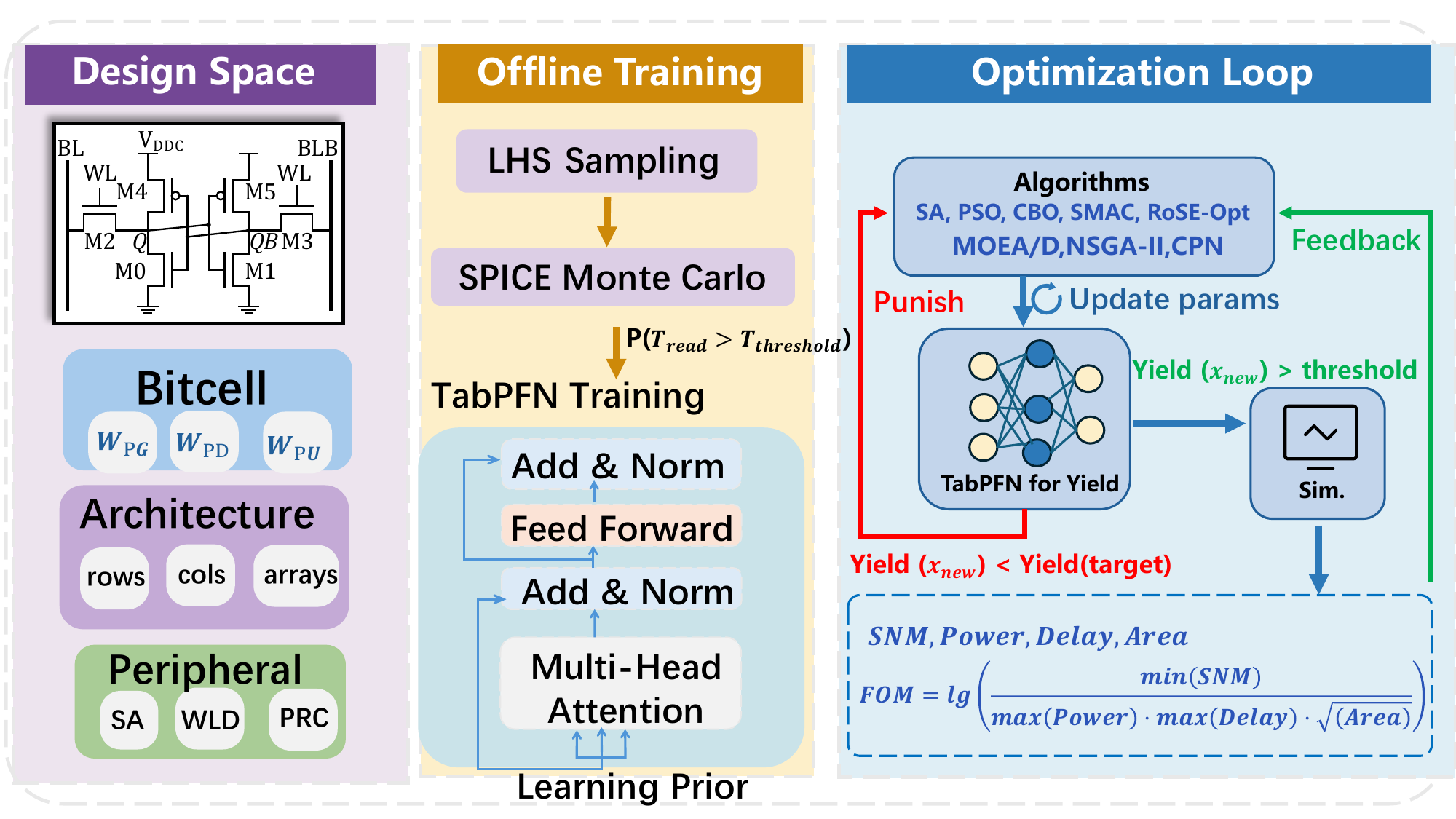}
   \caption{Framework overview: joint design space (left), offline training of the TabPFN yield estimator (middle), and online optimization loop (right; SA: simulated annealing).}
  \label{fig:framework}
\end{figure}

Fig.~\ref{fig:framework} and Algorithm~\ref{alg:main} outline the framework, which runs in two stages. \emph{Offline}, Latin hypercube sampling draws design points from the joint design space of Table~\ref{tab:design_space} together with process-variation samples; each pair is simulated once with the reduced-order model, and the results, after feature selection, become the training context of a TabPFN yield estimator. \emph{Online}, an optimizer proposes a candidate $\mathbf{x}_n$; one reduced-order SPICE call returns its nominal SNM, power, delay, and area, hence its FoM of Eq.~\eqref{eq:fom}, and one TabPFN forward pass returns its estimated yield $\hat{Y}_n$; both go back to the optimizer under a feasibility-first rule. When the budget is spent, the feasible Pareto front is verified by SPICE Monte Carlo. Section~\ref{sec:rom} describes the reduced-order model that keeps line~5 cheap, Section~\ref{sec:collapse} the process-variation collapse that makes line~6 possible, and Sections~\ref{sec:tabpfn_yield} and~\ref{sec:peripheral} the yield estimator and the search.

\begin{algorithm}[htb]
\caption{Optimization loop of the proposed framework. Line 5 reduces the circuit size from $O(\nrow\times\ncol)$ to $O(\nrow{+}\ncol)$; line 6 makes the yield query independent of the raw process-variation dimension.}
\label{alg:main}
\begin{algorithmic}[1]
\REQUIRE Design space $\Omega$, yield target $Y_\mathrm{tgt}$, budget $N_\mathrm{max}{=}1500$, TabPFN $G_{\Theta^*}$
\ENSURE Yield-guaranteed Pareto front $\mathcal{P}^*$
\STATE Train $G_{\Theta^*}$ offline on 10{,}000 SPICE samples
\STATE Initialize the optimizer
\FOR{$n = 1$ to $N_\mathrm{max}$}
  \STATE $\mathbf{x}_n \gets$ optimizer.propose()
  \STATE $(\mathrm{SNM}, P, D, A) \gets \mathrm{SPICE}_\mathrm{ROM}(\mathbf{x}_n)$;\; $\mathrm{FoM}_n \gets$ Eq.~(\ref{eq:fom})
  \STATE $\hat{Y}_n \gets \mathrm{TFM\_yield}(\mathbf{x}_n, G_{\Theta^*}, M)$ via Eq.~(\ref{eq:yield_est});\; $\mathrm{feas}_n \gets \hat{Y}_n \geq Y_\mathrm{tgt}$
  \STATE optimizer.update$(\mathbf{x}_n, \mathrm{FoM}_n, \hat{Y}_n, \mathrm{feas}_n)$
\ENDFOR
\STATE $\mathcal{P}^* \gets$ feasible Pareto front, verified via SPICE Monte Carlo
\RETURN $\mathcal{P}^*$
\end{algorithmic}
\end{algorithm}

\subsection{Reduced-Order Model for SRAM Circuits}
\label{sec:rom}

\begin{figure}[t]
  \centering
  \includegraphics[width=\linewidth]{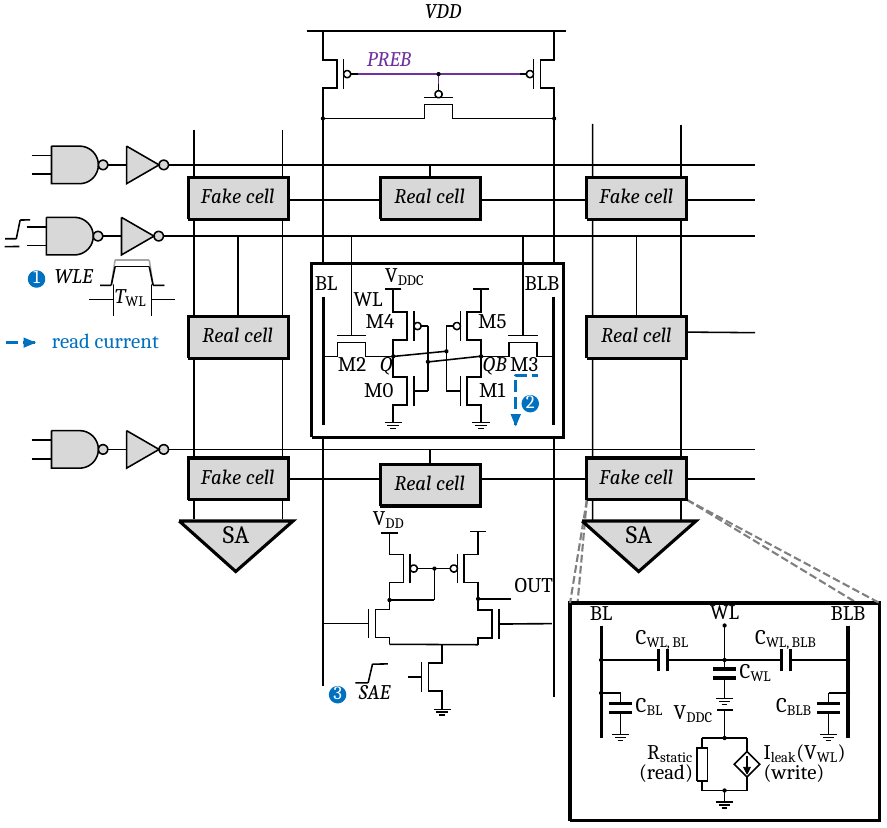}
    \caption{Reduced-order model. The accessed row and column and all peripherals stay at transistor level; \ding{172}--\ding{174}: wordline enable, read current, SA enable. Inset: the equivalent network replacing each idle cell.}
  \label{fig:equiv_circuit}
\end{figure}

During a read or write, an unselected cell's wordline is nominally low and its access transistors are off, so it affects the accessed cell mainly through parasitic loading and leakage rather than through its stored value; the wordline glitches that briefly violate this during writes are handled by the leakage model below. The ROM therefore keeps the accessed row and column, together with the complete peripheral circuitry (decoder, WLD, PRC, SA, column mux, write driver), at transistor level, and replaces every idle cell with a port-wise equivalent network at its bitline (BL), complementary bitline (BLB), and wordline (WL) terminals plus a supply-leakage branch. Fig.~\ref{fig:equiv_circuit} shows the resulting array-level structure with the actual PRC, WLD, and SA topologies, and, in its inset, the complete equivalent network that replaces each idle cell. Port-wise idle-cell equivalents with geometry-derived parameters were first used for timing only~\cite{model}, and our earlier OpenOpt~\cite{openopt} extended them to timing and power. The ROM here differs in three respects: it keeps the full accessed row and column at transistor level, it adds wordline--bitline cross-coupling, and it models leakage per operating scenario. Retaining the full accessed row and column is not optional: a variant that keeps only the target cell fails outright in write simulation, since equivalent branches carry no storage state and cannot reproduce the current paths of conducting access transistors.

\begin{figure}[t]
  \centering
  \begin{minipage}[b]{0.48\linewidth}
    \centering
    \includegraphics[width=\linewidth]{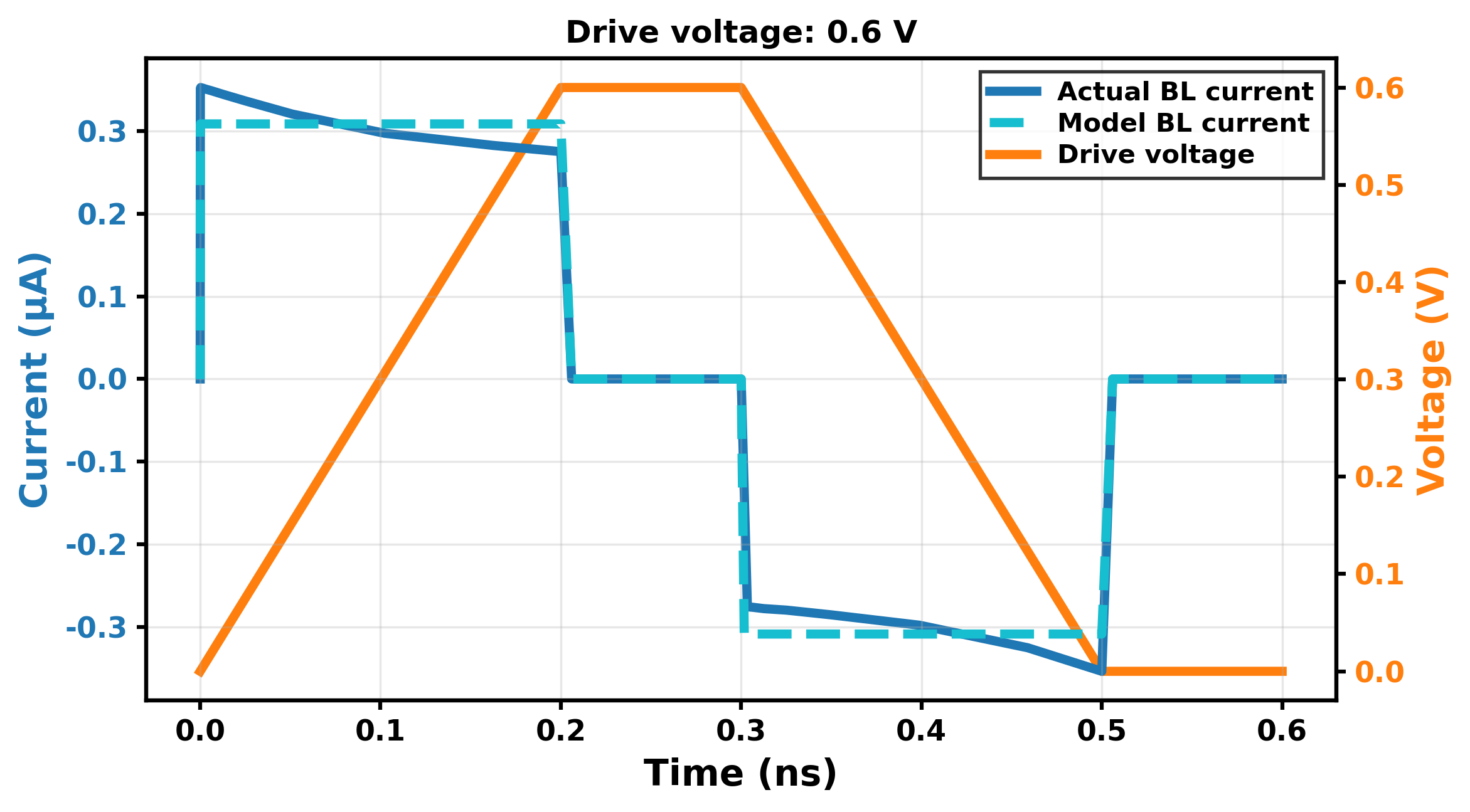}\\
    \footnotesize (a) BL current, BL excitation
  \end{minipage}
  \hfill
  \begin{minipage}[b]{0.48\linewidth}
    \centering
    \includegraphics[width=\linewidth]{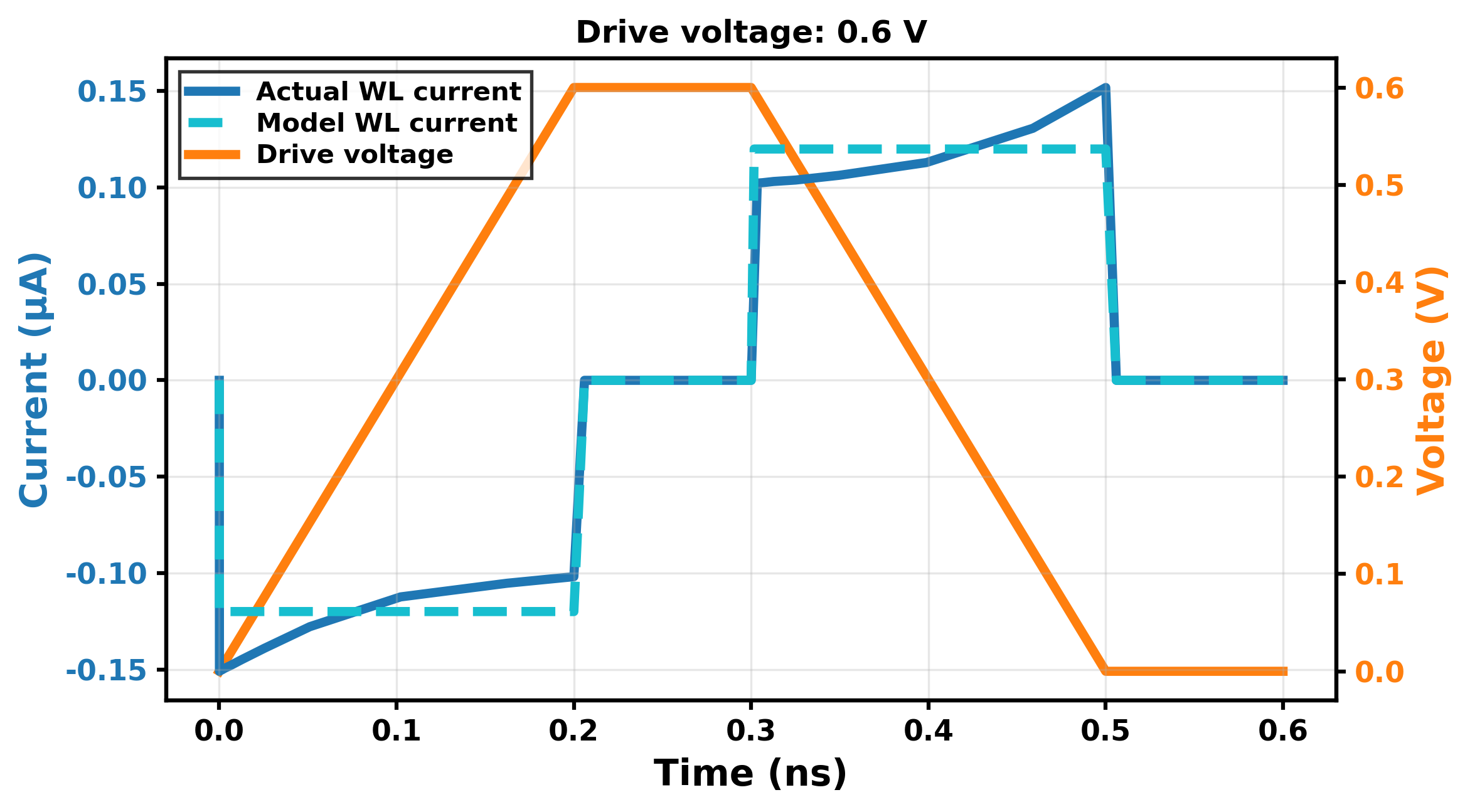}\\
    \footnotesize (b) Induced WL current, BL excitation
  \end{minipage}
  \caption{Port-model validation at $0.6\,V_\text{DD}$: equivalent model (dashed) against transistor-level simulation (solid).}
  \label{fig:port_validation}
\end{figure}

Each equivalent is characterized once at the single-cell level rather than estimated from layout geometry: a step stimulus is applied to one port while the others are held fixed, and the integrated port current gives $C=\int i\,dt/\Delta V$ (idle ports are predominantly capacitive, so series port resistance is neglected). The same testbenches expose a coupling that earlier port models omit: when BL or BLB toggles, an induced current appears at the WL terminal, so explicit cross-coupling capacitances $C_\text{WL,BL}$ and $C_\text{WL,BLB}$ are extracted by splitting the drive-side and sense-side charges, $C_\text{couple}=Q_\text{sense}/\Delta V$ and $C_\text{self}=(Q_\text{drive}-Q_\text{sense})/\Delta V$. Because the ports are nonlinear, the linear capacitances are anchored at $0.6\,V_\text{DD}$, near the typical operating midpoint. Fig.~\ref{fig:port_validation} checks them there against transistor-level port currents; the induced WL current in Fig.~\ref{fig:port_validation}(b) is exactly the component a ground-capacitance-only model cannot produce.

Leakage is modeled per operating scenario, which lets the model report power and not only timing, an aspect that matters once leakage rivals dynamic power. In read simulations the idle cells sit in a stable latched state, so their leakage is a steady direct current folded into a resistor $R_\text{static}=V_\text{DDC}/I_\text{avg}$ from the cell supply $V_\text{DDC}$ ($=V_\text{DD}$) to ground. Write simulations break this picture: bitline transitions and decoder races induce glitches on unselected wordlines that reach 60--70\% of $V_\text{DD}$, briefly opening access transistors, so leakage becomes strongly $V_\text{WL}$-dependent. It is captured by a WL-controlled current source backed by a 100-point lookup table of peak supply current versus $V_\text{WL}$, interpolated online.

Idle cells on the same line share identical electrical boundary conditions, so their equivalents merge in parallel before simulation, Eq.~\eqref{eq:merge}. For a $\nrow\times\ncol$ sub-array, each non-accessed column holds $\nrow{-}1$ idle cells, each non-accessed row holds $\ncol{-}1$, and $(\nrow{-}1)(\ncol{-}1)$ idle cells share the $V_\text{DDC}$ rail:
\begin{equation}
\begin{gathered}
  C_\text{BL,total} = (\nrow{-}1)\, C_\text{BL,unit},\\
  C_\text{WL,total} = (\ncol{-}1)\, C_\text{WL,unit},\\
  R_\text{static,total} = \frac{R_\text{static,unit}}{(\nrow{-}1)(\ncol{-}1)},
\end{gathered}
\label{eq:merge}
\end{equation}
and the coupling capacitances merge the same way. A simulation thus holds the accessed row and column plus a handful of lumped branches instead of the full $\nrow\times\ncol$ array.

Partitioning capacity into $n_a$ sub-arrays is priced analytically rather than resimulated. The $\lceil\log_2 n_a\rceil$-stage selection tree adds a delay $\Delta D_\text{cs}=\tau_\text{cs}\lceil\log_2 n_a\rceil$; column-mux switching adds $\Delta D_\text{mux}=\tau_\text{mux}\lceil\log_2\mu\rceil$ in delay and $\Delta P_\text{mux}=(n_a{-}1)\,P_\text{mux}$ in power; and when the effective output width $\ncol/\mu$ falls below the required word width $w_\text{out}$, the word is assembled over $k=\lceil w_\text{out}\,\mu/\ncol\rceil$ access rounds, giving the macro-level read delay $D'_\text{rd}=(D_\text{rd}+\Delta D_\text{cs}+\Delta D_\text{mux})\,k$. This steers the search away from extreme partitions.

\subsection{Process Variation Dimensionality Collapse}
\label{sec:collapse}

Section~\ref{sec:rom} reduces the circuit size; it does not by itself reduce the number of process parameters. Process variation is modeled as local mismatch in three independent process parameters of each MOS, $V_\text{th0}$, $u_0$, and $V_\text{off}$, which form the diagonal Gaussian $\xi$ of Eq.~\eqref{eq:yield}. A 6T bitcell thus carries 18 process-variation parameters, three for each of its six transistors, and the peripheral circuits carry three per MOS, a count unrelated to their 17 design variables. Varying every transistor of the array therefore gives $\xi$ $18\,\nrow\times\ncol$ process-variation dimensions however the circuit is simulated, too many for a surrogate model of yield. The idle-cell argument of Section~\ref{sec:rom} applies to process variation as well: an idle cell's access transistors are off regardless of the mismatch sampled for that cell, so its own variation enters the read path, to first order, only through the parasitic load already captured by its equivalent network. Process variation is therefore sampled only on the transistor-level portion retained by the ROM, i.e., every cell on the accessed row and column and the peripheral circuits, while the merged idle-cell loads are held at nominal, consistent with OpenYield's evaluation setting~\cite{openyield}. The yield-relevant process-variation dimensionality thus drops from $18\,\nrow\times\ncol$ (scaling with sub-array area) to $18(\nrow{+}\ncol{-}1)$ plus peripheral process-variation parameters (scaling with sub-array perimeter), roughly a $30\times$ reduction for the $64\times64$ sub-array of the main experiments, and feature selection (Section~\ref{sec:tabpfn_yield}) further compresses the estimator input to $\sim$48 dimensions.

\emph{Assumption and scope.} The collapse is accurate only when idle-cell deviations average out along a line. This holds for independent local mismatch, the random-dopant and line-edge mismatch that dominates minimum-size devices~\cite{pelgrom1989}: the summed leakage and load of the $\nrow{-}1$ idle cells on a bitline then deviate from nominal by a relative amount shrinking as $1/\sqrt{\nrow{-}1}$, so holding them at nominal costs little. It does not hold for variation that is correlated across cells, such as spatial correlation, systematic gradients, or IR drop, because such deviations add up coherently along a column instead of cancelling. These effects, together with post-layout coupling, global variation beyond the discrete corners, and aging, are neither modeled nor covered by the validation of Section~\ref{sec:exp_collapse}; including them would require a few aggregate variation parameters per idle line.

\subsection{In-Context Yield Estimation}
\label{sec:tabpfn_yield}

Without the collapse, a $64\times64$ sub-array carries 73{,}728 process-variation parameters. Even after the collapse, the vector is too wide for a learned estimator: $18\times127=2{,}286$ bitcell process parameters plus the peripheral ones remain, against TabPFN's limit of 500 input features~\cite{tabpfn}. We therefore follow YMCA~\cite{ymca} in using TabPFN~\cite{tabpfn2023, tabpfn} as a yield estimator trained offline and queried online, preceded by feature selection. Latin hypercube sampling draws $N_d=200$ design points and $N_p=50$ process samples each, simulated with the ROM (10{,}000 SPICE calls, amortized once). The full feature pool $\mathcal{F}$ contains the cell and peripheral process-variation parameters together with the design and process--voltage--temperature (PVT) corner variables. LightGBM~\cite{lightgbm}, trained on the same samples to predict $t_\text{read}$, ranks $\mathcal{F}$ by importance; features are then added in rank order in batches of $B=10$, and the selected subset $S^*\subseteq\mathcal{F}$ is the batch prefix that maximizes the validation $R^2$ ($|S^*|\approx48$). Apart from $B$, the selection introduces no hyperparameter. With $\xi_{S^*}$ the variation part of $S^*$ and $\kappa$ the PVT corner, the estimator input is $z=[x;\xi_{S^*};\kappa]$ and its target is $y=t_\text{read}$; conditioning on $x$ lets TabPFN learn the mapping across the design space. For a candidate $x$, $M$ samples of $\xi$ drawn from the distribution of Eq.~\eqref{eq:yield} and projected onto $S^*$ give, in one batched forward pass,
\begin{equation}
  \hat{Y}(x) = \frac{1}{M}\sum_{i=1}^{M}\mathbf{1}\!\left[\hat{t}_\text{read}^{(i)} < t_\text{lim}\right],
  \label{eq:yield_est}
\end{equation}
where $\hat{t}_\text{read}^{(i)}$ is the predicted single-array read delay of sample $i$ and $t_\text{lim}$ is the read-timing limit of Eq.~\eqref{eq:yield}. With $M=1000$, one query takes about 5.4\,s on a single RTX 4090 GPU, nearly three orders of magnitude faster than a SPICE Monte Carlo reference at comparable dimensionality.

\subsection{Peripheral Co-Optimization and Search}
\label{sec:peripheral}\label{sec:cpn}

A read traverses precharge, WLD, bitcell access, bitline development, and SA in sequence. The SA's sizes and flavors set the offset that must stay below the bitline swing the bitcell produces, or the read fails~\cite{shen2022}; the WLD's NAND and INV stages, sized separately for their loading and rise/fall needs, set the wordline rise time that trades delay against power; the PRC sets precharge speed and equalization, on which the SA's sensing margin depends. With each evaluation scaling only with $\nrow{+}\ncol$, all 17 peripheral design variables join the bitcell and architecture in one search, exposing a bitcell-peripheral match that a decoupled flow cannot certify.

CPN~\cite{cpn} treats sizing as in-context inference: evaluated points $\{(x_i,\text{FoM}_i)\}$ serve as TabPFN's prompt, producing a discrete posterior in one forward pass and a closed-form Direct Expected Improvement, $\text{DEI}(x) = \sum_{k} w_k\max(0, b_k - f^*)$. We reuse it as one of eight optimizers, updating $f^*$ only on feasible solutions to bias DEI toward the feasible region; CPN and the yield estimator share the same TabPFN weights.

All eight optimizers apply the same feasibility-first rule: feasible solutions dominate infeasible ones regardless of objective value; among infeasible solutions, higher $\hat{Y}$ is preferred; infeasible solutions stay in the population for diversity but never enter the final result set. Single-objective ties break on FoM when both are feasible and on $\hat{Y}$ otherwise. For NSGA-II, non-dominated sorting places every feasible point in the first front; for MOEA/D, feasibility enters the Tchebycheff aggregation as an independent priority. Settings: simulated annealing (SimAnn)~\cite{sa} ($T_0=1000$, $\alpha=0.98$); PSO~\cite{pso} (pop.\ 20, $w=0.7$); CBO~\cite{cbo} (GP with constrained EI, following analog-sizing practice~\cite{bo_lyu}); SMAC~\cite{smac} (random forest); RoSE-Opt~\cite{roseopt} (GP-CBO with a PPO agent); MOEA/D~\cite{moead} ($h=17$); and NSGA-II~\cite{nsga2}. All eight share a 1{,}500-evaluation budget.

\section{Experiments}
\label{sec:results}

All experiments target a 32\,KB SRAM macro in FreePDK45~\cite{freepdk45}, simulated with its BSIM4 model in HSPICE-compatible decks. Process variation perturbs the three process parameters $V_\text{th0}$, $u_0$, and $V_\text{off}$ of every varied MOS independently, each with a relative standard deviation of 5\% of its nominal value; unless stated otherwise, simulations run at TT, 1.0\,V, and 27\,$^\circ$C. The read-timing limit is $t_\text{lim}=2.2$\,ns on the single-array read-path delay; the macro-level $T_\text{read}$ reported in Section~\ref{sec:eight_algo} additionally contains the selection-tree and column-mux overheads (Section~\ref{sec:rom}), which is why the 4.12\,ns baseline still reaches 99.37\% yield. TabPFN runs on one NVIDIA RTX 4090 and all other code on a 32-core Intel Xeon CPU. Each optimizer receives 1{,}500 SPICE-equivalent evaluations; the one-shot offline dataset of 10{,}000 calls is counted separately. Reported numbers are the best feasible solution per algorithm under $\hat{Y}\geq90\%$. The later audits (Sections~\ref{sec:exp_ec} and~\ref{sec:component}) ran in Xyce with the framework's current release; their values are compared only within each experiment.

\subsection{Reduced-Order Model Fidelity}
\label{sec:exp_ec}

\begin{figure}[t]
  \centering
  \includegraphics[width=0.8\linewidth]{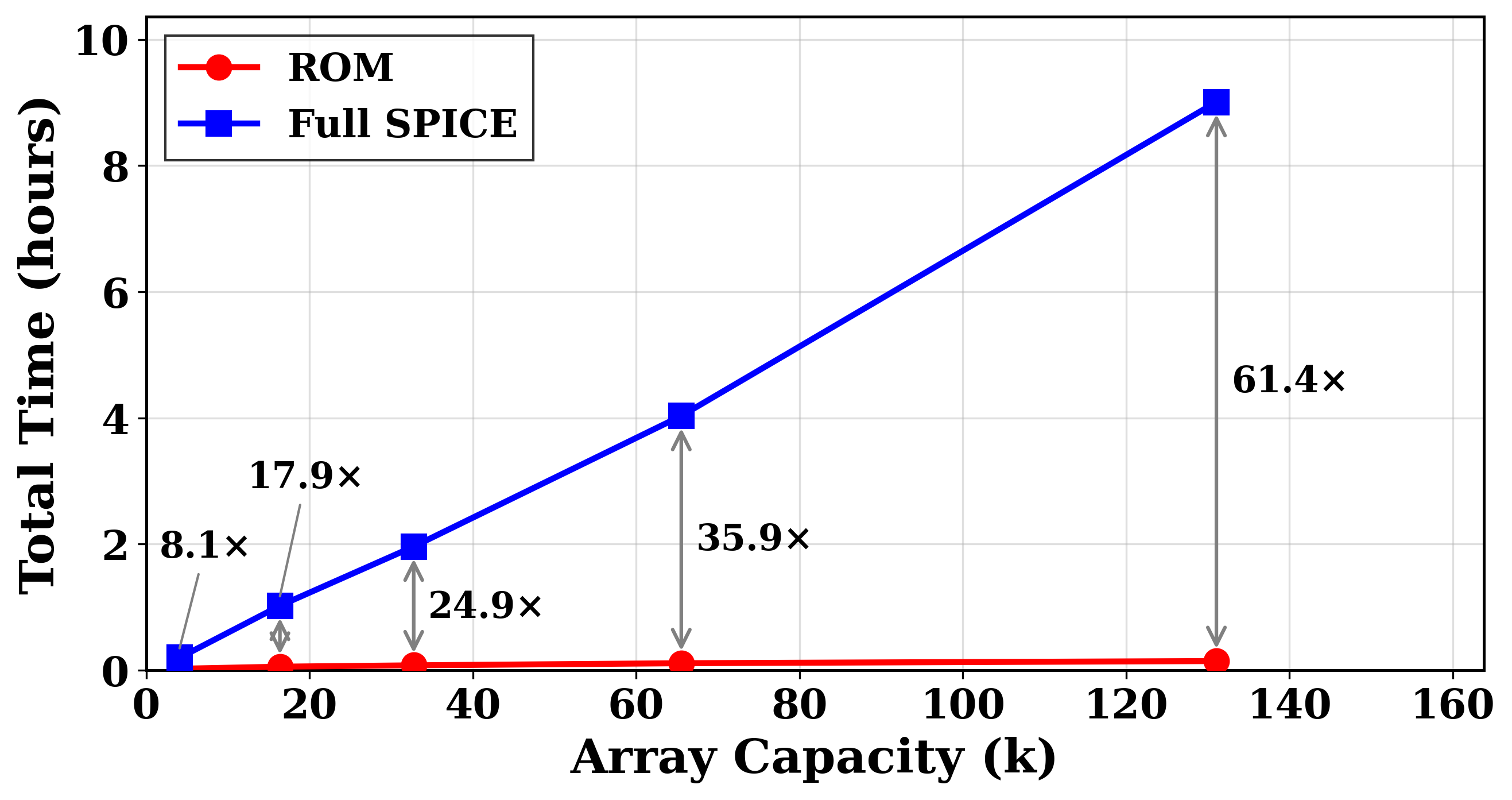}
  \caption{ROM speedup over full SPICE. Full-SPICE runtime grows super-linearly with array capacity; ROM runtime stays nearly flat, reaching 61.4$\times$ at $256\times512$.}
  \label{fig:speedup}
\end{figure}

Table~\ref{tab:accel_detail} compares the ROM against full SPICE at three array sizes. Read and write delay errors stay within 0.22\% and power errors within 1.68\%. Read-delay error shrinks as the array grows, as the target cell's share of the parasitic budget is diluted; the remaining errors vary with size but stay inside these bounds. Fig.~\ref{fig:speedup} shows the speedup growing with array size and reaching 61.4$\times$ at $256\times512$: the full-array circuit size grows as $O(\nrow\times\ncol)$, while the ROM's grows only as $O(\nrow{+}\ncol)$.

\begin{table}[b]
\caption{ROM vs.\ full SPICE (Real) at three array sizes. No training data is used to obtain the ROM parameters; powers are reported as magnitudes.}
\label{tab:accel_detail}
\centering
\small
\setlength{\tabcolsep}{2pt}
\renewcommand{\arraystretch}{1.05}
\resizebox{\columnwidth}{!}{%
\begin{tabular}{l|ccc|ccc|ccc}
\hline
\multirow{2}{*}{\textbf{Metric}} &
  \multicolumn{3}{c|}{\textbf{$32\!\times\!16$}} &
  \multicolumn{3}{c|}{\textbf{$128\!\times\!64$}} &
  \multicolumn{3}{c}{\textbf{$512\!\times\!512$}} \\
\cline{2-10}
 & ROM & Real & Err.\% & ROM & Real & Err.\% & ROM & Real & Err.\% \\
\hline
$D_\text{rd}$ (ns)         & 0.571  & 0.571  & $-$0.05 & 1.47  & 1.47  & $-$0.03 & 4.99 & 4.99 & $-$0.01 \\
$P_\text{rd,avg}$ (mW)     & 0.116  & 0.115  & 0.50    & 1.45  & 1.47  & $-$0.86 & 43.5 & 43.9 & $-$0.92 \\
$P_\text{rd,dyn}$ (mW)     & 0.317  & 0.315  & 0.53    & 3.91  & 3.95  & $-$0.92 & 119  & 120  & $-$0.97 \\
$P_\text{rd,stc}$ ($\mu$W) & 2.45   & 2.47   & $-$0.83 & 55.7  & 55.4  & 0.60    & 1100 & 1090 & 0.79 \\
$D_\text{wr}$ (ns)         & 0.358  & 0.358  & 0.03    & 0.490 & 0.490 & 0.06    & 1.16 & 1.16 & 0.22 \\
$P_\text{wr,avg}$ (mW)     & 0.0729 & 0.0738 & $-$1.27 & 0.866 & 0.872 & $-$0.67 & 25.8 & 26.0 & $-$0.59 \\
$P_\text{wr,dyn}$ (mW)     & 0.198  & 0.200  & $-$1.28 & 2.32  & 2.34  & $-$0.71 & 69.2 & 69.7 & $-$0.69 \\
$P_\text{wr,stc}$ ($\mu$W) & 2.25   & 2.27   & $-$0.79 & 37.2  & 37.1  & 0.32    & 1110 & 1090 & 1.68 \\
\hline
\end{tabular}
}
\end{table}

A later audit covers the axes Table~\ref{tab:accel_detail} holds fixed, against matched full-array netlists: 6T and 10T cells in read and write, three PVT corners at $16\times16$ (TT 1.0\,V/25\,$^\circ$C, SS 0.9\,V/125\,$^\circ$C, FF 1.1\,V/$-40$\,$^\circ$C), and two opposite aspect ratios at TT ($16\times64$, $64\times16$). All 20 ROM/full pairs pass 94{,}404 functional and waveform checks; delay stays within 0.28\% and average power within 0.45\% (4.64\% for its static/dynamic split). The speedup is only 1.8$\times$ at these sizes: a $16\times16$ ROM still keeps 31 of 256 cells and the periphery at transistor level.

\subsection{Process-Variation Collapse Validation}
\label{sec:exp_collapse}

\begin{figure}[t]
  \centering
  \includegraphics[width=0.8\linewidth]{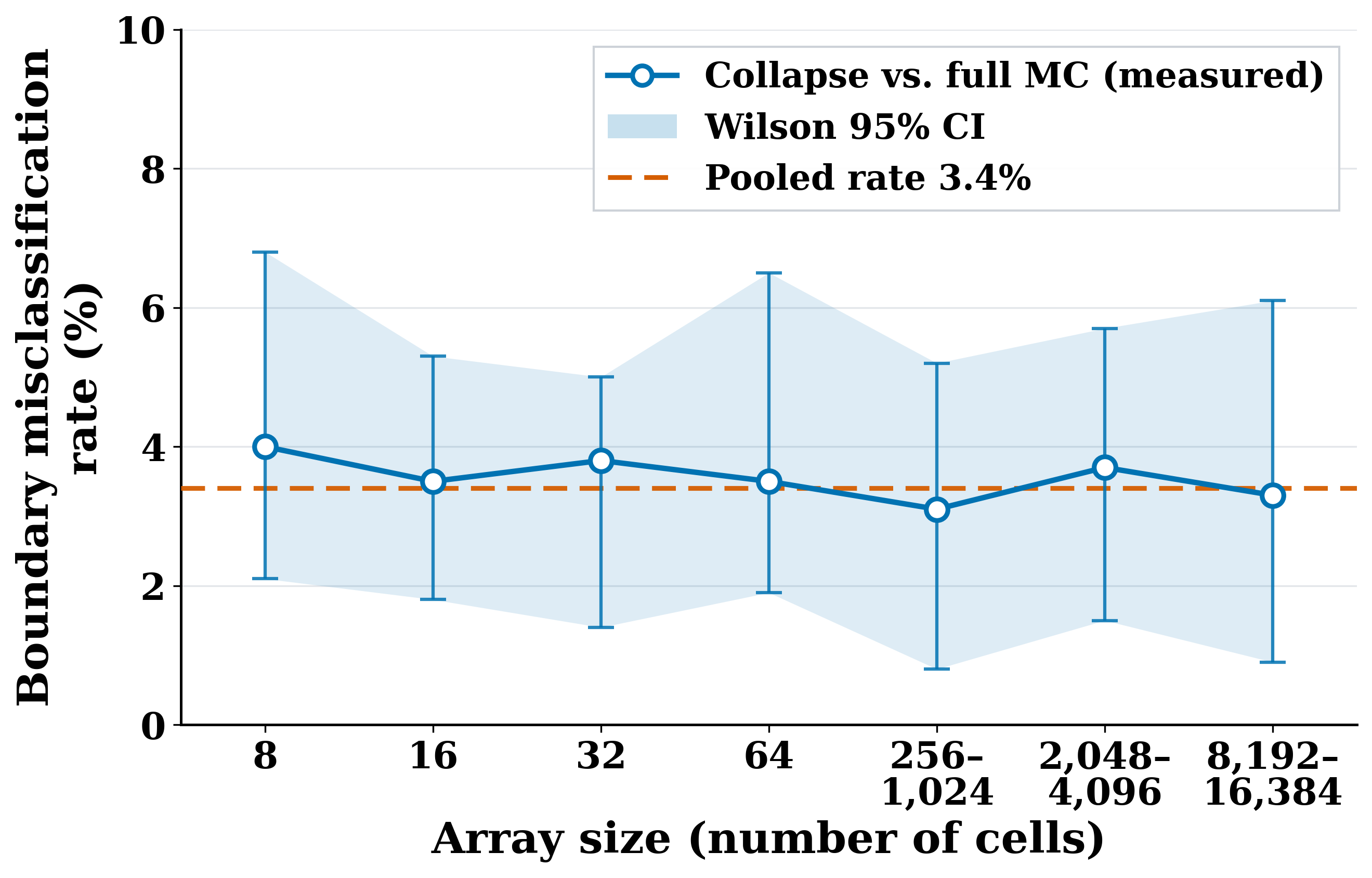}
  \caption{Boundary misclassification rate of the process-variation collapse near $Y_\text{tgt}=90\%$ across array sizes (8--16{,}384 cells): 3.1\%--4.0\%, with no systematic growth toward larger arrays. Error bars and shaded band: Wilson 95\% intervals; dashed line: pooled rate (3.4\%).}
  \label{fig:collapse}
\end{figure}

This experiment prices the collapse of Section~\ref{sec:collapse} against a full Monte Carlo reference with independent variation on every transistor, including the periphery, at sizes where that reference remains tractable. Table~\ref{tab:collapse_validation} lists the 20 $\nrow\times\ncol$ configurations, grouped into three capacity bands, each band with a fixed 5{,}000-simulation budget. The mean absolute yield error stays between 0.87\% and 1.26\%, with no upward trend at the largest sizes. The 90\% feasibility decision, which actually steers the search, agrees with the reference in 341 of 353 test designs. Fig.~\ref{fig:collapse} adds individual arrays of 8--64 cells to the three bands of Table~\ref{tab:collapse_validation} (3.1\%, 3.7\%, and 3.3\%) and shows the misclassification rate holding at 3.1\%--4.0\% across all sizes, around a pooled 3.4\%, with overlapping confidence intervals and no growth toward larger arrays. The reference itself, 2{,}764 hours in total at this budget, is why the collapse is unavoidable. The $64\times64$ and $128\times64$ sub-arrays selected below are among the validated configurations.

\begin{table}[t]
\caption{Yield estimation error of the process-variation collapse (process variation on the accessed path only) against a full Monte Carlo reference (process variation on every transistor). Yield error is the absolute difference between the two yield estimates, in \%; boundary accuracy is the fraction of test designs with the same decision $Y\geq90\%$.}
\label{tab:collapse_validation}
\centering
\footnotesize
\setlength{\tabcolsep}{3pt}
\renewcommand{\arraystretch}{1.1}
\resizebox{\columnwidth}{!}{%
\begin{tabular}{>{\raggedright\arraybackslash}p{3.0cm}ccc}
\toprule
\textbf{Configurations ($\nrow\times\ncol$)} & \textbf{Yield err.} & \textbf{Boundary acc.} & \textbf{Ref.\ MC cost} \\
\midrule
16$\times$16, 16$\times$32, 32$\times$16, 16$\times$64, 32$\times$32, 64$\times$16 & 0.87\% & 96.9\% (94/97) & 5{,}000 sims, 259\,h \\
\midrule
16$\times$128, 32$\times$64, 64$\times$32, 128$\times$16, 32$\times$128, 64$\times$64, 128$\times$32 & 1.26\% & 96.3\% (130/135) & 5{,}000 sims, 753\,h \\
\midrule
32$\times$256, 64$\times$128, 128$\times$64, 256$\times$32, 64$\times$256, 128$\times$128, 256$\times$64 & 1.21\% & 96.7\% (117/121) & 5{,}000 sims, 1{,}752\,h \\
\bottomrule
\end{tabular}
}
\end{table}

\subsection{TabPFN Surrogate Accuracy}
\label{sec:tabpfn_acc}

\begin{figure}[t]
  \centering
  \includegraphics[width=0.8\linewidth]{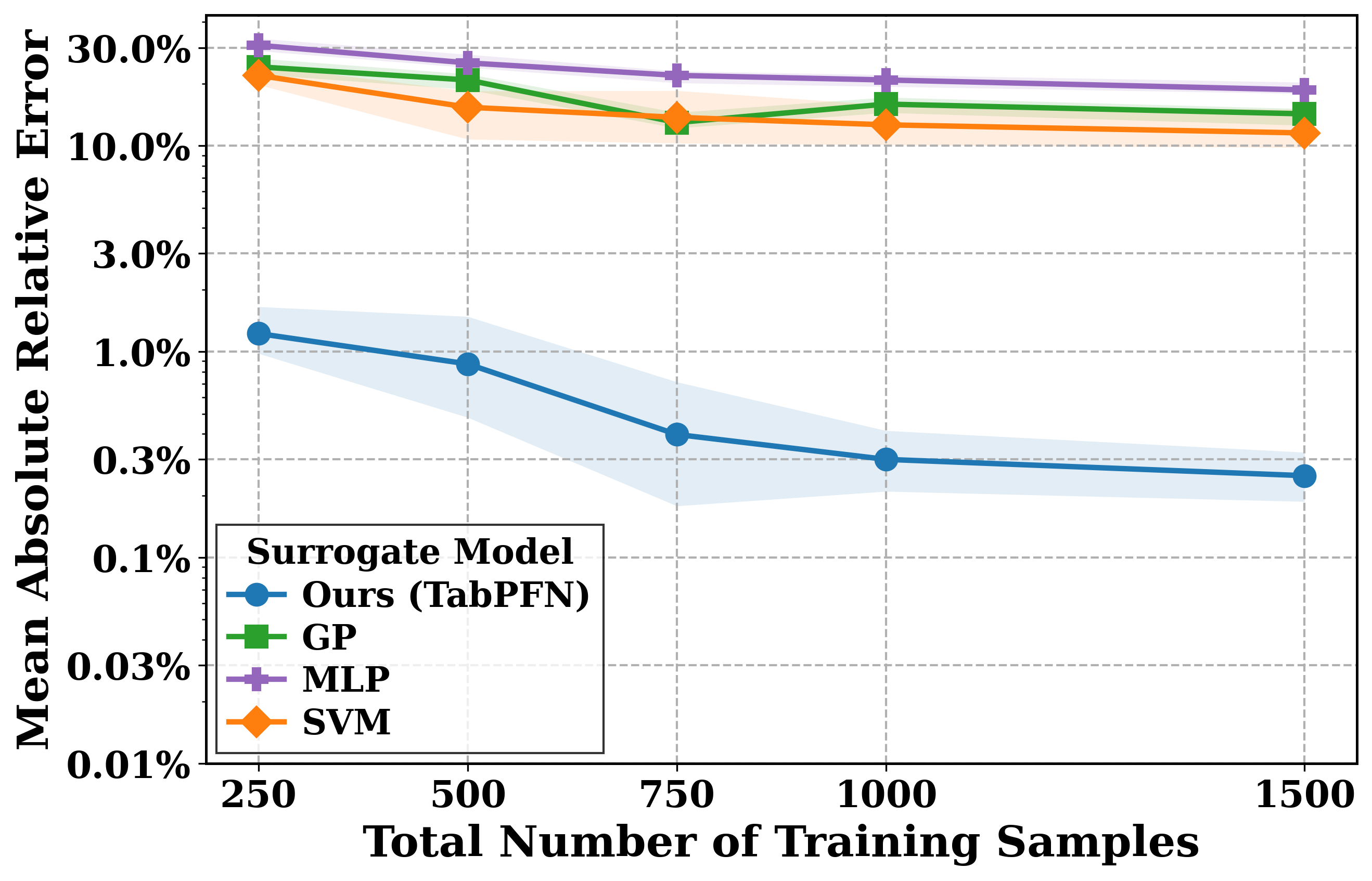}
  \caption{Read-delay prediction error (MARE) vs.\ training-set size for TabPFN and the GP, MLP, and SVM baselines. TabPFN falls below 1\% at 500 samples; shaded bands are $\pm$1 std over five seeds.}
  \label{fig:surrogate}
\end{figure}

Fig.~\ref{fig:surrogate} compares TabPFN against Gaussian Process (GP), Multi-Layer Perceptron (MLP), and Support Vector Machine (SVM) baselines on the same mapping, predicting $t_\text{read}$ from the design vector and the projected variation sample, as the training budget grows from 250 to 1{,}500 SPICE samples (mean absolute relative error, MARE, on a held-out set, five seeds; baselines use library-default hyperparameter ranges, TabPFN uses none). TabPFN stays one to two orders of magnitude more accurate throughout: 0.27\% at 1{,}500 samples versus approximately 12\%--19\% for the baselines, and 1.2\% at only 250 samples, already below any baseline at its largest budget. Errors of 10\%--30\% would flip feasibility decisions near the 90\% boundary in both directions; sub-1\% MARE stays well within full Monte Carlo's own statistical noise.

\begin{table*}[!t]
\caption{Design parameters and performance across eight optimization algorithms (FreePDK45, 32\,KB, joint bitcell + peripheral). All reported solutions satisfy $\hat{Y}\geq90\%$; FoM per Eq.~(\ref{eq:fom}) in SI units; $T_\text{read}$ is the macro-level read delay; CPN, the best-performing algorithm, in bold. SimAnn: simulated annealing.}
\label{tab:main_result}
\centering
\small
\setlength{\tabcolsep}{2pt}
\renewcommand{\arraystretch}{1.05}
\begin{tabular*}{\textwidth}{@{\extracolsep{\fill}}
  l | c c c c c c c c c}
\hline
\textbf{Parameter / Metric}
  & \textbf{w/o Opt.}
  & \textbf{MOEA/D} & \textbf{NSGA-II} & \textbf{SMAC}
  & \textbf{RoSE} & \textbf{SimAnn} & \textbf{CBO}
  & \textbf{CPN} & \textbf{PSO} \\
\hline
\textit{[Arch]} Array size ($\nrow\times\ncol$)
  & $32{\times}32$ & $64{\times}64$ & $64{\times}64$ & $128{\times}64$
  & $64{\times}64$ & $64{\times}64$ & $64{\times}64$ & $\mathbf{64{\times}64}$ & $64{\times}64$ \\
\textit{[Arch]} \# Arrays
  & 256 & 64  & 64  & 32  & 64  & 64  & 64  & \textbf{64}  & 64  \\
\textit{[Bitcell]} $W_{\mathrm{PD}}$ ($\mu$m)
  & 0.205 & 0.130 & 0.105 & 0.133 & 0.090 & 0.048 & 0.132 & \textbf{0.135} & 0.135 \\
\textit{[Bitcell]} $W_{\mathrm{PU}}$ ($\mu$m)
  & 0.090 & 0.090 & 0.110 & 0.121 & 0.108 & 0.045 & 0.113 & \textbf{0.129} & 0.135 \\
\textit{[Bitcell]} $W_{\mathrm{PG}}$ ($\mu$m)
  & 0.135 & 0.091 & 0.137 & 0.086 & 0.101 & 0.103 & 0.076 & \textbf{0.068} & 0.068 \\
\textit{[Bitcell]} $L$ (nm)
  & 50.0  & 71.3  & 72.3  & 72.7  & 71.4  & 74.1  & 73.3  & \textbf{70.1}  & 70.3  \\
\textit{[SA]} $W_{\mathrm{SA,p}}$ ($\mu$m)
  & 0.540 & 0.175 & 0.256 & 0.130 & 0.137 & 0.262 & 0.114 & \textbf{0.103} & 0.095 \\
\textit{[SA]} $W_{\mathrm{SA,n}}$ ($\mu$m)
  & 0.270 & 0.228 & 0.514 & 0.274 & 0.324 & 0.876 & 0.265 & \textbf{0.378} & 0.441 \\
\hline
$T_{\mathrm{read}}$ (ns)
  & 4.120 & 2.185 & 2.318 & 2.462 & 2.418 & 3.017 & 2.418 & \textbf{2.150} & 2.171 \\
$T_{\mathrm{write}}$ (ns)
  & 1.294 & 1.317 & 1.079 & 1.225 & 1.156 & 1.053 & 1.076 & \textbf{1.043} & 1.167 \\
$P_{\mathrm{max}}$ (mW)
  & 6.27 & 5.278 & 5.209 & 5.742 & 4.690 & 4.660 & 5.727 & \textbf{4.920} & 4.822 \\
Area (mm$^{2}$)
  & 0.563 & 0.462 & 0.516 & 0.471 & 0.448 & 0.492 & 0.461 & \textbf{0.412} & 0.499 \\
Min SNM (V)
  & 0.256 & 0.231 & 0.268 & 0.307 & 0.270 & 0.248 & 0.311 & \textbf{0.316} & 0.316 \\
FoM
  & 13.12 & 13.47 & 13.49 & 13.50 & 13.55 & 13.40 & 13.52 & \textbf{13.67} & 13.63 \\
$\hat{Y}$ (\%)
  & 99.37 & 98.08 & 97.81 & 98.72 & 98.33 & 98.34 & 97.76 & \textbf{98.15} & 97.72 \\
\hline
\end{tabular*}
\end{table*}
 
\subsection{Eight-Algorithm Comparison}
\label{sec:eight_algo}

Table~\ref{tab:main_result} reports each algorithm's design under the shared $\hat{Y}\geq90\%$ constraint and 1{,}500-evaluation budget. CPN reaches the best FoM (13.67) and the lowest read delay (2.150\,ns), with a 47.8\% read-delay, 26.8\% area, and 21.5\% peak-power reduction over the unoptimized baseline at $\hat{Y}=98.15\%$; PSO follows closely (FoM 13.63). Peripheral sizing does not converge uniformly: PSO drives the SA PMOS width to 0.095\,\textmu m and CPN to 0.103\,\textmu m, both well inside the search range, while simulated annealing stops at 0.262\,\textmu m. Architecture, by contrast, does converge: seven of eight select a $64\times64$ array (SMAC alone $128\times64$), reflecting a shared trade-off between parasitic-limited large arrays and overhead-heavy small ones.

\begin{figure}[t]
  \centering
  \begin{minipage}[b]{0.7\linewidth}
    \centering
    \includegraphics[width=\linewidth]{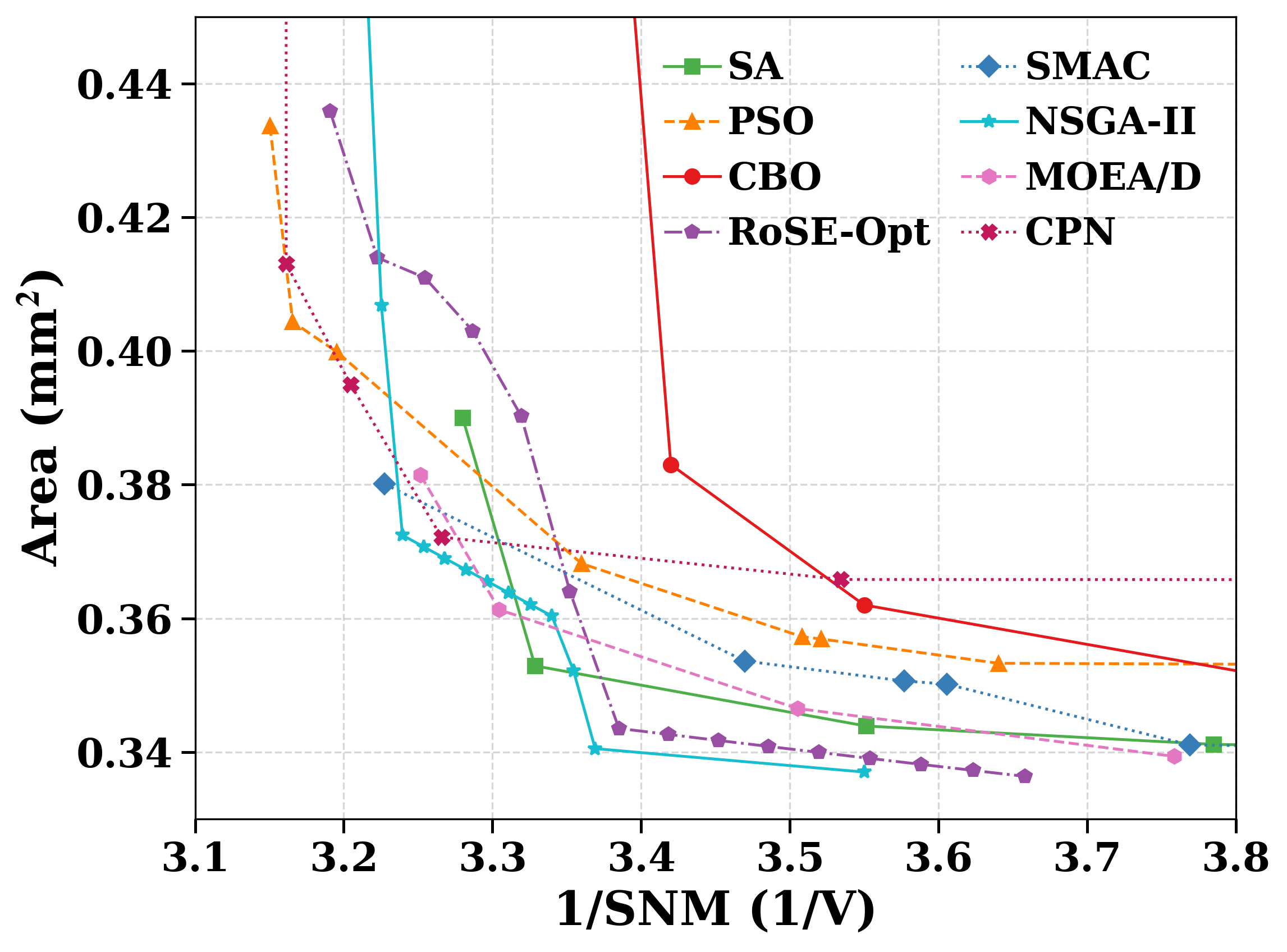}\\
    \footnotesize (a) Area vs.\ $1/\text{SNM}$
  \end{minipage}
  \hfill
  \begin{minipage}[b]{0.7\linewidth}
    \centering
    \includegraphics[width=\linewidth]{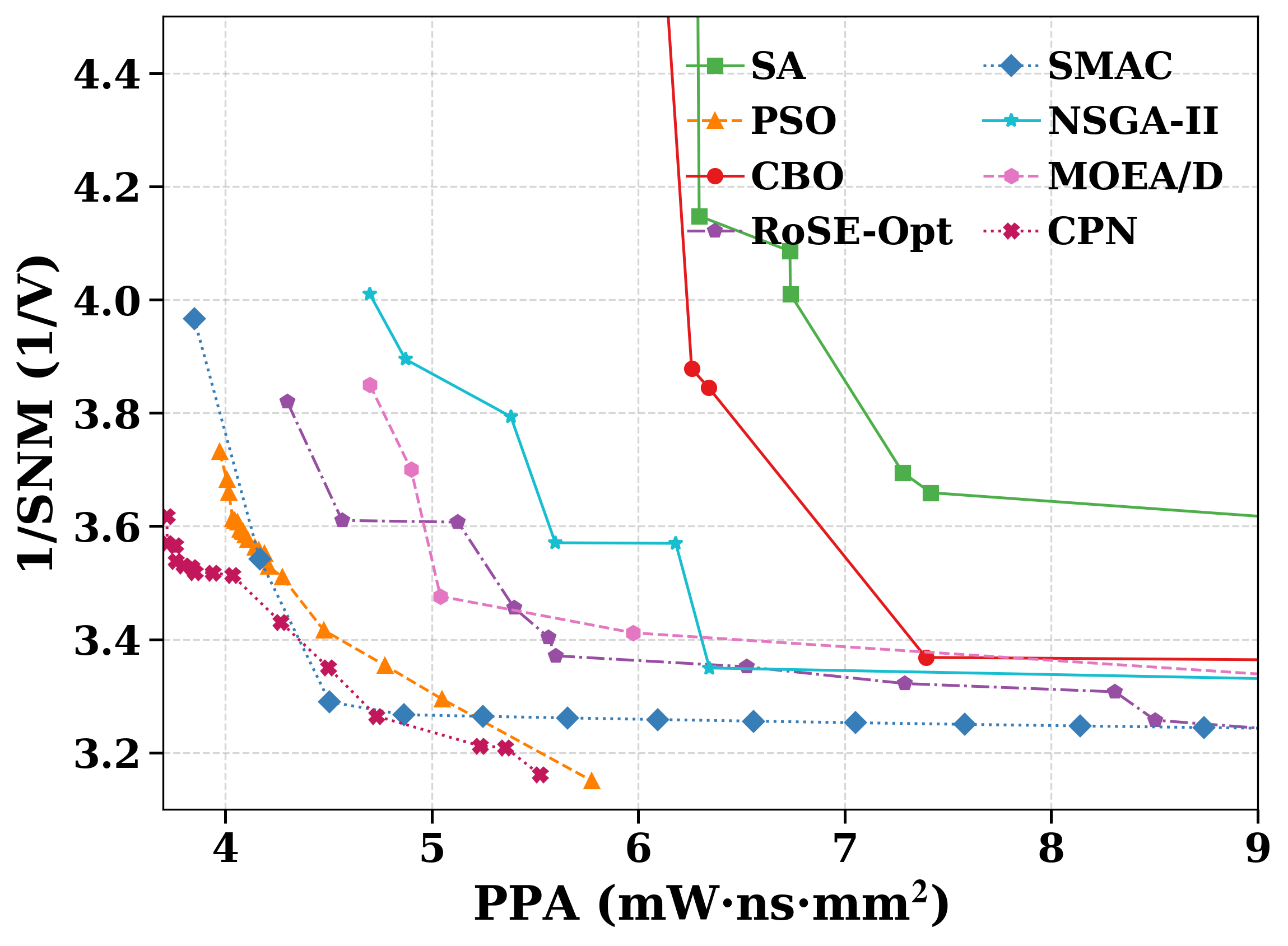}\\
    \footnotesize (b) PPA $=P_\text{max}\cdot D_\text{max}\cdot\text{Area}$ vs.\ $1/\text{SNM}$
  \end{minipage}
  \caption{Yield-constrained ($\hat{Y}\geq90\%$) Pareto fronts of the eight optimizers: (a)~area-stability and (b)~PPA-stability trade-offs. In the legends, SA denotes simulated annealing (SimAnn), not the sense amplifier.}
  \label{fig:pareto}
\end{figure}

Fig.~\ref{fig:pareto} shows the yield-constrained Pareto fronts, on which every point satisfies $\hat{Y}\geq90\%$. Its PPA axis is $\text{PPA}=P_\text{max}\cdot D_\text{max}\cdot\text{Area}$ (mW$\cdot$ns$\cdot$mm$^2$), without the square root used in the FoM of Eq.~\eqref{eq:fom}. On the area--$1/\text{SNM}$ front, CPN and PSO occupy the high-SNM end, whereas NSGA-II, RoSE-Opt, MOEA/D, and simulated annealing reach lower area at lower SNM. On the PPA--$1/\text{SNM}$ front, CPN lies lowest over most of the PPA range, followed by PSO and SMAC. The peripheral shrinkage examined next is thus a property of the best-found solution, not of all eight searches.

\subsection{Recoverable Margin at the Best Solution}
\label{sec:margin}

Peripheral variables let the best solution move in ways a bitcell-only search cannot: CPN drives the SA PMOS width from 0.540 down to 0.103\,\textmu m (81\% smaller) and the PRC PMOS width from 0.270 down to 0.092\,\textmu m (66\% smaller), while read delay falls 47.8\%, area falls 26.8\%, and $\text{SNM}_\text{min}$ as reported in Table~\ref{tab:main_result} rises 23.4\% (0.256 to 0.316\,V; Section~\ref{sec:limitations} discusses writability), all at $\hat{Y}=98.15\%$, above the 90\% target. Since the other seven algorithms do not reach the same peripheral sizes, this is evidence that such margin can exist and be found in this $64\times64$, FreePDK45, 90\%-yield setting, not a bound on the margin conventional designs generally carry.

\subsection{Ablation: Architecture and Bitcell vs.\ Full Joint Search}
\label{sec:ablation_s012}

Table~\ref{tab:ablation_cpn} isolates the two steps with CPN under the same yield constraint. Consolidating 256 small $32\times32$ sub-arrays into 64 mid-sized $64\times64$ arrays with bitcell resizing (S0$\to$S1) contributes most of the log-scale gain: FoM 13.12 to 13.54 ($+0.42$), with 40.7\% less read delay, 24.9\% less peak power, and 14.4\% less area. Adding the 17 peripheral design variables (S1$\to$S2) lifts FoM to 13.67; the $+0.13$ step corresponds to a $10^{0.13}\approx1.35\times$ improvement in $\mathrm{SNM}/(P\cdot D\cdot\sqrt{\text{Area}})$ on an already-optimized foundation, and it re-opens the bitcell ($W_\mathrm{PU}$ up 26.5\%) together with the periphery, a coupling a bitcell-then-periphery flow forfeits. Two metrics regress slightly: write delay (0.998 to 1.043\,ns), which stays well below the read delay that sets $D_\text{max}$ in Eq.~\eqref{eq:fom}, and peak power (4.706 to 4.920\,mW, $+4.5\%$); the search spends them to buy read speed, area, and SNM.

\begin{table}[!t]
\caption{Ablation with CPN: architecture and bitcell only (S1) vs.\ full joint search (S2), same yield constraint at every stage. S0: unoptimized default ($32\times32$, 256 arrays); its $W_\mathrm{PD}$ is a default value outside the search range.}
\centering
\footnotesize
\setlength{\tabcolsep}{2pt}
\renewcommand{\arraystretch}{1.0}
\begin{tabular*}{\columnwidth}{@{\extracolsep{\fill}}l|ccc|cc}
\hline
\textbf{Metric}
  & \textbf{\begin{tabular}[c]{@{}c@{}}S0:\\Base\end{tabular}}
  & \textbf{\begin{tabular}[c]{@{}c@{}}S1:\\Bitcell\end{tabular}}
  & \textbf{\begin{tabular}[c]{@{}c@{}}S2:\\Joint\end{tabular}}
  & \begin{tabular}[c]{@{}c@{}}$\boldsymbol{\Delta}$\\(S0$\!\to\!$S1)\end{tabular}
  & \begin{tabular}[c]{@{}c@{}}$\boldsymbol{\Delta}$\\(S1$\!\to\!$S2)\end{tabular} \\
\hline
Array size                    & $32{\times}32$ & $64{\times}64$ & $64{\times}64$ & changed  & --- \\
\# Arrays                     & 256   & 64    & 64    & changed  & --- \\
NMOS $V_t$                    & VTG   & VTH   & VTH   & switched & --- \\
PMOS $V_t$                    & VTG   & VTH   & VTL   & switched & switched \\
$W_{\mathrm{PD}}$ ($\mu$m)    & 0.205 & 0.135 & 0.135 & $\downarrow$34.1\% & --- \\
$W_{\mathrm{PU}}$ ($\mu$m)    & 0.090 & 0.102 & 0.129 & $\uparrow$13.3\%   & $\uparrow$26.5\% \\
$W_{\mathrm{PG}}$ ($\mu$m)    & 0.135 & 0.078 & 0.068 & $\downarrow$42.2\% & $\downarrow$12.8\% \\
$L$ (nm)                      & 50.0  & 71.1  & 70.1  & $\uparrow$42.2\%   & $\downarrow$1.4\% \\
$W_{\mathrm{SA,p}}$ ($\mu$m)  & 0.540 & 0.540 & 0.103 & --- & $\downarrow$81\% \\
$W_{\mathrm{SA,n}}$ ($\mu$m)  & 0.270 & 0.270 & 0.378 & --- & $\uparrow$40\% \\
$W_{\mathrm{PRC,p}}$ ($\mu$m) & 0.270 & 0.270 & 0.092 & --- & $\downarrow$66\% \\
$L_{\mathrm{PRC}}$ (nm)       & 50.0  & 50.0  & 53.8  & --- & $\uparrow$8\% \\
\hline
$T_{\mathrm{read}}$ (ns)      & 4.120 & 2.443 & 2.150 & $\downarrow$40.7\% & $\downarrow$12.0\% \\
$T_{\mathrm{write}}$ (ns)     & 1.294 & 0.998 & 1.043 & $\downarrow$22.9\% & $\uparrow$4.5\% \\
$P_{\mathrm{max}}$ (mW)       & 6.27  & 4.706 & 4.920 & $\downarrow$24.9\% & $\uparrow$4.5\% \\
Area (mm$^2$)                 & 0.563 & 0.482 & 0.412 & $\downarrow$14.4\% & $\downarrow$14.5\% \\
Min SNM (V)                   & 0.256 & 0.274 & 0.316 & $\uparrow$7.0\%    & $\uparrow$15.3\% \\
FoM                           & 13.12 & 13.54 & \textbf{13.67} & $\uparrow$+0.42 & $\uparrow$+0.13 \\
$\hat{Y}$ (\%)                & 99.37 & 99.21 & 98.15 & --- & --- \\
\hline
\end{tabular*}
\label{tab:ablation_cpn}
\end{table}

\subsection{Component Ablation against Full Monte Carlo}
\label{sec:component}

We stack the collapse and the ROM on one fixed panel, one layer at a time, against a full-array, all-device Monte Carlo reference. The 12 designs take the S0--S2 sizes of Table~\ref{tab:ablation_cpn} plus nine stress and interpolation points fixed before any run, straddling the 90\% boundary, on $16\times16$ sub-arrays so that the reference stays tractable. Each design and layer uses 100 read samples, with a read-timing limit of 1.59\,ns set for this $16\times16$ panel. Neither layer flips a feasibility decision: confining variation to the accessed path, and then also swapping in the ROM, both match all 12 reference decisions with a mean absolute yield error of 0.83\%. The largest errors, 5.0\% and 7.0\%, occur on a 21\%-yield design and lie within about 1.2 standard errors ($\approx$5.8\%) of the difference between two 100-sample estimates. The collapse barely shortens a simulation (2.59 to 2.38\,h per design under eight concurrent jobs), as its purpose is dimensionality; the ROM halves it (1.22\,h) even at this size. A 1{,}500-evaluation search would still need a projected $\sim$1{,}800\,h of serial Monte Carlo, which the TabPFN query of Eq.~\eqref{eq:yield_est} replaces with a batched forward pass of about 5.4\,s per design. Pushing only the bitcell to the weak end of its range keeps yield at 100\%, whereas pushing only the periphery there drops it to 6--10\%.

\section{Limitations and Conclusion}
\label{sec:limitations}

All yield results, including the 341/353 and 12/12 agreements, assume independent local mismatch (Section~\ref{sec:collapse}); stability and write ability are checked only as pass/fail, and disturb, leakage, and coupling faults are not checked. Mismatch is held at 5\% of nominal regardless of device area, so the shrunken SA and PRC devices see no added mismatch and the recovered peripheral margin may be optimistic. ROM fidelity is established for 512 to 262{,}144 cells and, across cells, operations, and corners, up to 1{,}024 cells. The search does trade writability for read stability: the cell ratio $W_\text{PD}/W_\text{PG}$ rises from 1.52 to 1.99, strengthening read stability~\cite{seevinck1987}, while the pull-up ratio $W_\text{PU}/W_\text{PG}$ rises from 0.67 to 1.90, weakening writability. Write margin enters the search only through $\text{SNM}_\text{min}$, so a production flow would add a write-margin floor.

We jointly optimized SRAM bitcell, peripheral, and array-architecture variables under an array-level yield constraint, enabled by a reduced-order model that reduces both the circuit size and the process-variation dimensionality from $O(\nrow\times\ncol)$ to $O(\nrow{+}\ncol)$. The best solution, from CPN, cuts the SA PMOS width by 81\% and read delay by 47.8\% at 90\% yield, pointing to margin that conventional peripheral sizing leaves unclaimed; turning the pass/fail checks into margin constraints is the next step.

\newpage


\end{document}